\documentclass[preprint,12pt]{elsarticle}

\usepackage{array}
\usepackage{amssymb}
\usepackage{graphicx}
\usepackage{multirow}
\usepackage{booktabs}
\usepackage{placeins}
\usepackage{float}
\usepackage[percent]{overpic}
\usepackage{xcolor}
\usepackage{hyperref}
\hypersetup{hidelinks}
\graphicspath{{figs/}}
\begin{document}
\begin{frontmatter}

\title{Continuous Authentication via Keystroke Biometrics with TempCharBERT}

\author[unileiria]{Miguel Carvalho Susano}
\author[attribit]{Charles Carrington}
\author[unileiria]{Jos\'e Ribeiro}
\author[unileiria]{Leonel Santos}
\ead{leonel.santos@ulo.pt}
\affiliation[unileiria]{organization={University of Leiria and Oeste, Computer Science and Communications Research Centre},
                   city={Leiria},
                   country={Portugal}}
\affiliation[attribit]{organization={Attribit-ID Lda.},
                   city={Évora},
                   country={Portugal}}

\begin{abstract}
TempCharBERT combines a pre-trained language model with keystroke timing to
verify users from natural free text, making it a strong candidate for continuous
authentication. Deploying it requires both an evaluation protocol representative
of a user population and a path from model scores to access decisions. We
evaluate TempCharBERT across a $30$-user cohort under a training regime with no
duplicated or synthetic samples. A longer training budget reduces the average
Equal Error Rate from $17\%$ to $15\%$, and validation-based checkpointing and
multi-objective hyperparameter optimisation then reduce it to $12\%$, with AUC
improving for both tuning and held-out users.
DET-curve and matched-FAR analyses confirm that these gains reflect improved
score separation rather than threshold shifts. We then embed each per-user
verifier in a continuous-authentication architecture in which successive typing
windows produce genuine-user scores and a policy translates them into
coordinated revocation across Keycloak and SAML applications. In a
$100$-trial benchmark, every impostor decision removed the user's Keycloak and
Rocket.Chat sessions, with sub-second latency from scoring to logout. The result is a reproducible path from keystroke scoring to enforced
access decisions.
\end{abstract}


\end{frontmatter}

\clearpage

\section{Introduction}
Authentication has traditionally relied on a single verification event at login,
after which a session is assumed to remain trustworthy until it is closed.
Continuous authentication removes that assumption by verifying
identity repeatedly during a session from passively captured signals, narrowing
the window in which an attacker can exploit an already authenticated session.
Keystroke dynamics is an attractive signal for this purpose: it
needs no hardware beyond the keyboard already in use, it is sampled during
ordinary work, and free-text designs are the direct analogue of session-long
verification. The wider move away from memorised secrets towards
user-specific traits, visible in passwordless paradigms such as FIDO2
\cite{10839395}, strengthens interest in such passive signals. In this study,
``continuous'' refers to repeated verification of successive typing windows.
The complete loop therefore needs both a verifier that scores those windows and
an enforcement path that acts when the scores cease to support the identity
established at login \cite{9853506}.

TempCharBERT \cite{10810697} was the first model to fuse a pre-trained language
model with dwell and flight times, allowing a decision to use both typed
characters and typing rhythm, and this study builds directly on that design.
The original study reports an EER of $0.0022$ on the LSIA dataset. A
reproducibility study asks whether a published result can be obtained again
from the reported method and available artefacts. Adrian Essig's independent
reproduction showed that the reported performance is sensitive to three
choices: resampling the genuine class, which the original authors confirmed
they addressed with an imbalance-learning library and fixed-length
segmentation; the learning rate found in the released notebook; and evaluating
a representative user, as in the original single-user protocol
\cite{essig_keystroke_2025}. TempCharBERT is not a complete
continuous-authentication system by itself: it is the scoring component that
must be routed by the logged-in identity, evaluated repeatedly and connected to
a response policy.

Those three observations motivate this paper, but they are not the three
interventions evaluated here. We first define a controlled baseline in which
each training example is a distinct window of human typing. We then test, in
order, a longer training budget, validation-based checkpoint selection with
early stopping, and multi-objective hyperparameter search. This scope covers the
data, optimisation and decision stages implicated by the reproduction while
leaving the TempCharBERT architecture unchanged. This controlled sequence makes
the contribution of each intervention directly measurable.

Our protocol pursues a different goal from the original evaluation rather than
correcting it. We hold the number of independent genuine windows fixed so that
each change in error can be attributed to one intervention, and we report a
cohort because a deployed system must serve every enrolled user. Resampling
remains effective, and a study whose objective is the lowest attainable error
would reasonably choose otherwise.

We ask three questions and state the answers in advance. \emph{RQ1: What does
TempCharBERT achieve when class balance is obtained without duplicating or
synthesising genuine samples?} A fixed-budget run obtains an EER of $0.1474$
over $30$ enrolled users. \emph{RQ2: How much do checkpoint selection and
hyperparameter search improve that controlled pipeline?} With a separate split
for checkpoint selection, the former obtains $0.1354$ EER. The balanced searched
configuration obtains $0.1225$ over the cohort and improves AUC on both the
tuning panel and held-out users. \emph{RQ3: Does an improved operating point reflect better score
separation or only a different decision threshold?} A re-thresholding diagnostic
confirms improved score separation for validation-based checkpointing and the
selected balanced configuration.

The paper makes five contributions to continuous keystroke authentication.
First, it extends the evaluation of TempCharBERT from a single user to a
$30$-user cohort under a no-duplication, no-synthesis protocol.
Second, it separates the effect of restoring a selected checkpoint from the
computational role of early stopping. Third, it tests whether a configuration
selected on a $15$-user panel transfers to $15$ other users using an independent
final split. Fourth, it connects model scores to operational consequences by
reporting the genuine-window rejections required to reach target impostor
acceptance rates. Fifth, it defines how a per-user TempCharBERT verifier fits
inside a continuous-authentication architecture, from passive keystroke capture
to model-independent session revocation in Keycloak and protected applications.
A separate benchmark measures verification and enforcement latency with one
fixed verifier. 
The contribution is therefore both methodological and architectural: we do not
propose a new TempCharBERT model variant, but provide a controlled evaluation
protocol and a concrete integration path from its scores to enforcement.

The remainder of the paper is organised as follows. Section~\ref{background}
positions TempCharBERT among keystroke and continuous-authentication systems,
including prior identity-platform integrations, and summarises the independent
reproduction. Section~\ref{continuousarchitecture} presents the contributed
continuous-authentication architecture and the technology stack of its
prototype. Section~\ref{dataset} describes LSIA
and the cohort construction. Section~\ref{experimentaldesign} defines the task,
data splits, interventions and architecture benchmark. Section~\ref{results}
answers the research questions and reports the benchmark timings,
Section~\ref{limitations} states the limitations and next steps, and
Section~\ref{conclusion} summarises the conclusions.
\section{Background and Related Work}
\label{background}
This section reviews free-text keystroke verification and its evaluation
protocols, continuous-authentication systems and their integration with identity
platforms, and TempCharBERT with its independent reproduction.

\subsection{Keystroke Dynamics, Benchmarks and Evaluation Protocol}
Free-text keystroke verification uses the timing of ordinary typing rather than a
fixed password. Its main signals are dwell time, the duration of a key press, and
flight time, the interval between presses. A verifier compares current typing
with the logged-in user's behaviour and repeating that decision over a session turns
it into a continuous-authentication signal. Methods range from
distance and one-class detectors to recurrent and Transformer models. Their
reported performance varies substantially with the dataset and protocol
\cite{9853506}.

Protocol variation is not a minor reporting issue. Killourhy and Maxion evaluated
fourteen detectors on the same data and showed that evaluation procedure can
change their ranking \cite{killourhy_comparing_2009}. Later public datasets and
the Keystroke Verification Challenge reduce this ambiguity by fixing data,
metrics and splits \cite{dhakal_typing_2018,stragapede_kvc_2024,
stragapede_kvcongoing_2025}. We use EER because it is the principal metric in
TempCharBERT and these benchmarks. We report FAR and FRR together because either
rate on its own can be improved simply by moving the decision threshold.

Recent models use sequence learning to replace or complement hand-engineered
timing features. TypeNet and TypeFormer learn population representations from
free text \cite{acien_typenet_2022,stragapede_typeformer_2024}, while TSFN
combines recurrent and attention components \cite{wang_tsfn_2025}. Such models
can capture dependencies across a typing sequence, but remain sensitive to the
amount and diversity of fine-tuning data and to changes in user condition
\cite{9853506,11336949}. This sensitivity makes a fully specified evaluation
particularly important.

\subsection{Continuous Authentication and Identity-Platform Integration}
\label{continuousrelated}
Continuous authentication extends verification from the login event to the
whole session by monitoring behaviour passively, without explicit
re-authentication. Early surveys of mobile systems noted that most schemes had
been validated on small or medium-sized datasets, motivating larger benchmarks
and more robust models, while later reviews document a widening range of
modalities and argue that combining several biometric features with
privacy-preserving mechanisms is needed to balance security and usability
\cite{patel-continuous-auth-mobile,s21010092,s21175967,10552254}. Combining
signals also limits evasion. Mondal and Bours monitor keystroke and mouse
behaviour together, so that an attacker cannot avoid detection by restricting
activity to the unmonitored device, and update a dynamic trust value after
every user action \cite{mondal_study_2017}. Mart\'in et al.\ fuse several
behavioural sources at the feature level and compare new samples with
behavioural cores extracted per user \cite{martin_combining_2022}.

A second line of work asks when a user should be re-verified. Progressive
authentication on mobile phones treats that decision as a continuous trade-off
between confidence in the user's identity and interruption
\cite{180220}. Bansal and Ouda model continuous free-text authentication as a
sequential decision problem and train a per-user reinforcement-learning
verifier \cite{priyabansal-rl-continuous-auth}. Risk-Based Authentication (RBA)
applies related reasoning at login: statistical and machine-learning models
score contextual features such as IP address, device and time of access, and
request additional verification only when risk is high
\cite{freeman-who-are-you-ndss,8397628,10151855}. Deployments by major online
services nevertheless differ widely in the features they use and in how they
re-authenticate users \cite{wiefling-rba-in-the-wild}.

Few of these systems are connected to the identity platforms that issue and
revoke sessions. Bartos's adaptive-authentication extension for Keycloak is the
closest prior system: it extends Keycloak's authentication flows and
conditional executions to compute a per-attempt risk score, can query remote
risk services, and requires fewer factors when risk is low and more when it is
high \cite{bartos-adaptive-authn-keycloak}. It shows that a standards-based IAM
platform can host adaptive decisions, but it evaluates risk only during
authentication and does not verify behaviour or revoke access once the session
has been issued. Table~\ref{tab:relatedsystems} summarises these properties.
The architecture in Section~\ref{continuousarchitecture} adds the missing
combination: per-user keystroke verification during the session, linked to
coordinated revocation in Keycloak and its SAML applications.

\begin{table}[H]
\renewcommand{\arraystretch}{1.05}
\caption{Properties reported by related systems and the architecture
presented here. ``Partial'' marks re-evaluation at discrete authentication or
access events rather than during the session.}
\label{tab:relatedsystems}
\centering
\scriptsize
\setlength{\tabcolsep}{3pt}
\begin{tabular}{@{}lcccc@{}}
\toprule
System & Keystroke & In-session & IAM & Automated \\
 & verification & re-evaluation & integration & revocation \\
\midrule
TempCharBERT \cite{10810697} & \checkmark & --- & --- & --- \\
Keystroke and mouse \cite{mondal_study_2017} & \checkmark & \checkmark & --- & --- \\
RL verifier \cite{priyabansal-rl-continuous-auth} & \checkmark & \checkmark & --- & --- \\
Progressive authentication \cite{180220} & --- & \checkmark & --- & --- \\
RBA models \cite{freeman-who-are-you-ndss,8397628,10151855} & --- & partial & --- & --- \\
Adaptive Keycloak \cite{bartos-adaptive-authn-keycloak} & --- & --- & \checkmark & --- \\
\midrule
This work & \checkmark & \checkmark & \checkmark & \checkmark \\
\bottomrule
\end{tabular}
\end{table}

\subsection{TempCharBERT and Its Reproduction}
\label{tempcharbert}
TempCharBERT modifies CharBERT's character channel so that each character is
represented together with its dwell and flight times. A bidirectional GRU turns
the resulting sequence into a token-level temporal representation, which is then
combined with the pre-trained word channel. Unlike models trained
only for keystroke dynamics, it can therefore use both linguistic and timing
information. The original evaluation reports $90.14\%$ identification accuracy
and $0.0022$ authentication EER on LSIA, compared with $59.26\%$ and $0.0781$
for CharBERT \cite{10810697}.

Essig's later study had a broader purpose than reproducing this number: it also
tested unseen impostors, sample length, personalisation, synthetic enrollment
data and cross-language transfer. Its reproduction
ladder is the starting point for our work. With the stated configuration, EER
was $0.5768$, random oversampling reduced it to $0.2552$, the notebook learning
rate reduced it to $0.0507$, and fixed windows of $384$ keystrokes reduced it to
$0.0337$. Evaluation under the original single-user protocol then produced EERs
between $0.0034$ and $0.0337$, depending on the user evaluated. These results
show that the architecture can perform well, but also that the reported value
depends strongly on the data and protocol used to measure it
\cite{essig_keystroke_2025}.

Rather than seeking the combination that most closely recovers $0.0022$, we
measure training interventions in a common cohort pipeline. A second source of
ambiguity remains: FAR and FRR change both when the score distributions become
more separable and when the same scores are compared with a different threshold,
so two operating points alone do not establish that one model is better. The gap
addressed here is therefore an evaluation protocol that separates training improvements, score
separation and operating-threshold effects in continuous keystroke verification.

\section{TempCharBERT in the Continuous-Authentication Architecture}
\label{continuousarchitecture}

This section first describes the architecture as a set of roles and the
interfaces between them, independently of any product. It then describes the
technology stack used to build the prototype evaluated in
Section~\ref{architecturebenchmark}.

\subsection{Architectural Roles}
\label{architectureroles}

The architecture separates identity management from behavioural verification
and from enforcement. An \emph{identity provider} authenticates the user,
establishes the single sign-on (SSO) sessions and holds the authoritative
session state. \emph{Service providers} are the applications the user works in:
they trust the identity provider and accept federated logout from it. A
client-side \emph{collector} captures keystrokes while those sessions are
active. The \emph{Risk Monitor} scores the captured behaviour and applies a
response policy to the scores. The \emph{Force-Logout Orchestrator} turns a
threat event raised by that policy into enforcement, and a \emph{browser
extension} refreshes open application views so that a revoked session takes
visible effect.

The roles interact through four interfaces: keystroke windows tagged with the
authenticated subject, threat events, session termination with federated logout,
and refresh signals. Only the Orchestrator addresses the identity platform. An
integration layer within it translates each user-scoped enforcement request
into the platform's administration API and supported identity protocols, such
as SAML~2.0 and OpenID Connect. The Risk Monitor, the verifier and its training
workflow therefore do not depend on the platform that manages identities and
sessions, and supporting another platform requires adapting only that layer.

\subsection{Continuous-Authentication Loop}
\label{authenticationloop}

\begin{figure}[H]
\centering
\begin{overpic}[width=0.8\textwidth,trim=0 0 0 420,clip]{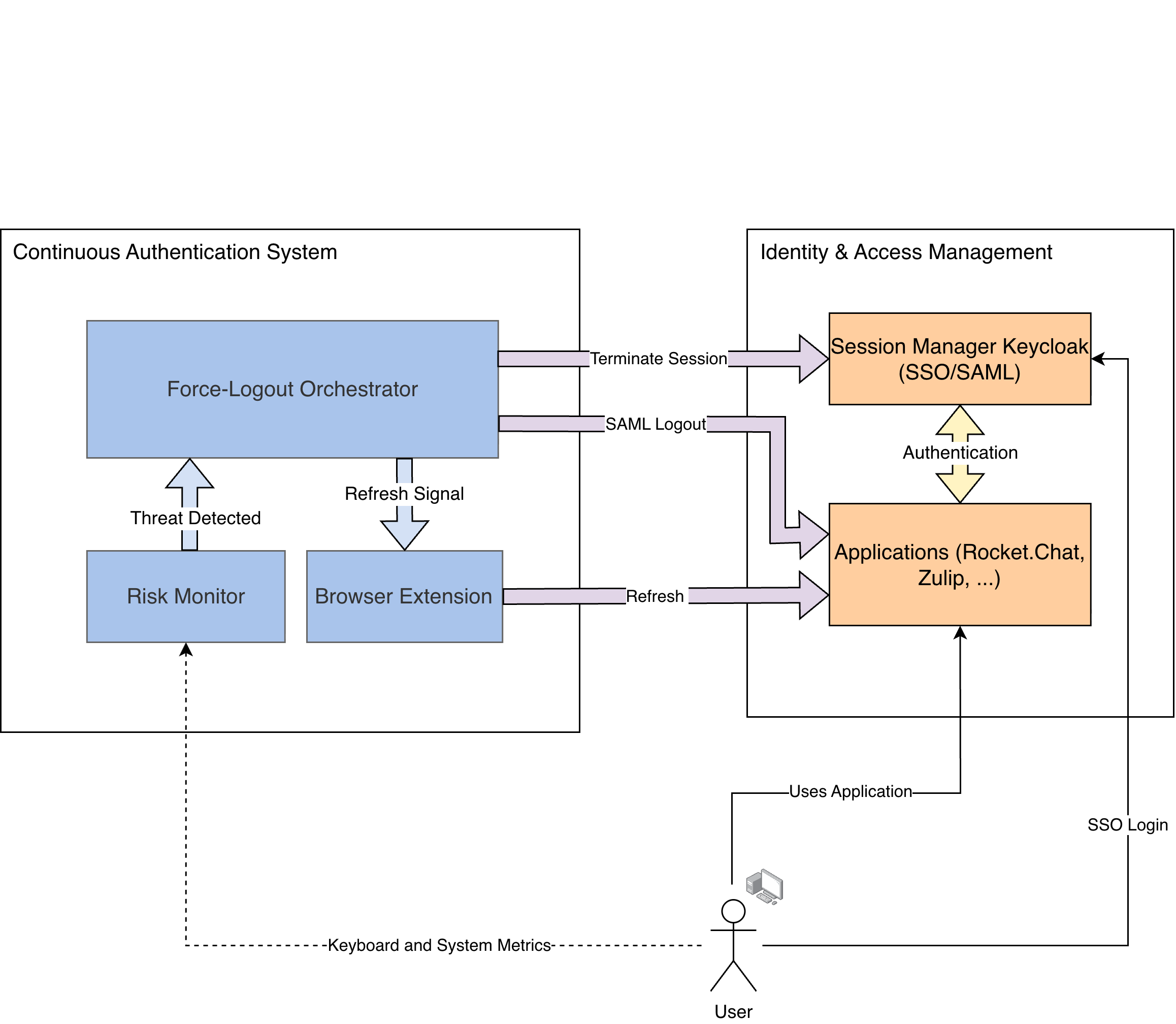}
\end{overpic}
\caption{TempCharBERT in the continuous-authentication architecture.}
\label{fig:highlevelarchitecture}
\end{figure}

Figure~\ref{fig:highlevelarchitecture} locates TempCharBERT within the resulting
continuous-authentication loop. The identity provider first establishes
identity $u$ and the application sessions through SSO. While those sessions
remain active, the collector records each character together with its dwell and
flight times. It groups the stream into the same $384$-keystroke windows used in
our experiments and sends each window, tagged with the authenticated subject, to
the Risk Monitor. The subject identifier routes each window to the verifier
enrolled for that user, which scores it against that user's typing behaviour.

When the response policy judges that the scores no longer support the identity
established at login, the Risk Monitor raises a threat event. The Orchestrator
then terminates the user's session at the identity provider, sends federated
logout to the participating service providers and asks the browser extension to
refresh open application views. The boundary between scoring, policy and
enforcement lets another behavioural signal enter the Risk Monitor without
changing TempCharBERT or the logout path. It also gives the reported errors a
direct system meaning: FAR counts impostor windows that would fail to support a
takeover response, whereas FRR counts genuine windows that could contribute to
unnecessary intervention.

\subsection{Prototype Technology Stack}
\label{technologystack}

The Risk Monitor and the Force-Logout Orchestrator are implemented in Python.
The Risk Monitor hosts the per-user TempCharBERT verifiers on PyTorch, using the
released implementation trained as described in
Section~\ref{experimentaldesign}. The Orchestrator signals the browser extension
over a WebSocket connection.

Keycloak serves as the identity provider. It is an open-source IAM platform that
maintains user and client sessions, supports SSO and logout through SAML and
OpenID Connect, and lets an administrator inspect or terminate a user's active
sessions \cite{keycloak-server-admin-guide}. It was chosen because previous
implementations have already integrated risk evaluation into its authentication
flows, notably Bartos's adaptive-authentication extension
\cite{bartos-adaptive-authn-keycloak}, and because it exposes the session
administration and standards-based logout that enforcement requires. The
Orchestrator authenticates to the Keycloak Admin API to look up the user and
remove the session, and constructs and signs the SAML logout requests sent to
the applications.

Rocket.Chat and Zulip are the service providers. Rocket.Chat can consume SAML
identity-provider metadata and exposes SSO and Single Logout configuration,
including integration with Keycloak \cite{rocketchat-saml-docs}. Zulip likewise
supports SAML SSO and both identity-provider- and service-provider-initiated
Single Logout, with documented Keycloak configuration \cite{zulip-saml-docs}.
Neither application performs TempCharBERT inference. Their role is to
demonstrate that a behavioural decision can be enforced across independent,
standards-compatible service providers without embedding the model in each
application.

\section{Dataset}
\label{dataset}

We use the LSIA free-text keystroke dataset, the same dataset on which
TempCharBERT was originally evaluated \cite{10810697} and on which the
independent reproduction \cite{essig_keystroke_2025} was conducted. It consists
of Spanish-language clinical free text typed in the course of routine work,
rather than transcribed prompts or fixed passwords. This makes it a realistic
source of natural free-text behaviour for repeated verification. Each
user directory holds discrete typing sessions, one file per session, recorded as
a sequence of triples: a Windows virtual-key code, the key hold (dwell) time, and
the flight time preceding the keystroke. Non-printing keys are preserved as
explicit tokens (\texttt{<BACKSPACE>}, \texttt{<ENTER>}, \texttt{<LSHIFT>},
\texttt{<CAPSLOCK>}), so the character stream retains editing behaviour. In the
cohort used here each user contributes $100$ human-typed sessions, with one
exception at $97$.

All of a user's sessions are concatenated
end-to-end into a single keystroke stream, which is then cut into non-overlapping
windows of $L = 384$ keystrokes, with the trailing partial window discarded.
Window boundaries are therefore determined by position in the concatenated
stream, not by session or sentence structure, so windows routinely begin and end
mid-word. This matches the segmentation used by \cite{essig_keystroke_2025}, and
$L = 384$ is the largest window that work examines. The window is the
representation the authentication model consumes: a deployed continuous system
scores successive windows as a session proceeds, and every figure reported here
is a per-window decision.

The cohort is a fixed list of $31$ user identifiers supplied to the preparation
script, not a rule applied to the population. We retain it unchanged so that our
figures remain comparable to the runs from which they were produced. Of these,
$30$ are enrolled as genuine users and each receives its own model. The
thirty-first, \texttt{LSIA-602371}, is never enrolled and appears only in
impostor pools. Every retained user contributes exactly $169$ windows, holding
enrollment depth constant. The original experiments split these into $135$
training and $34$ evaluation windows. For each verifier, the
validation-corrected runs reported in Section~\ref{validationresults} divide its
$34$ genuine windows deterministically into $17$ for checkpoint selection and
$17$ for final testing. The pooled $1{,}020$ impostor windows are divided into
two sets of $510$ by stratifying the binary genuine/impostor label. Individual
impostor identities are not separately stratified. No exact window is duplicated
between a verifier's partitions, and impostor training material is drawn only
from the training portions of other identities.
\section{Experimental Design}
\label{experimentaldesign}

The model is TempCharBERT as described in Section~\ref{tempcharbert}, used
without modification. The model experiments evaluate the per-user verifier
hosted by the Risk Monitor in Figure~\ref{fig:highlevelarchitecture} under a controlled
pipeline, so that changes in error rates can be attributed to the intervention
under study. A separate architecture benchmark uses one fixed verifier to
measure inference and the subsequent logout sequence.

\subsection{Task Formulation and Data Pipeline}
\label{setup}

Authentication is posed as binary verification rather than identification. For
each enrolled user $u$ we train an independent model that answers one question:
does this typing sample belong to $u$? All samples from any other user are
relabelled as \emph{impostor}, so $30$ enrolled users yield $30$ independently
trained models, each with its own weights, its own early-stopping trajectory and
its own decision threshold. This is why every result is reported per user and
then macro-averaged: the cohort figure is an average over $30$ separate models,
and the reported dispersion is across independently trained systems.
Identification would instead ask which known identity produced
a sample. Verification is the closer match to continuous authentication because
the identity provider already supplies the logged-in identity $u$ and the Risk Monitor only
needs to decide whether the current window remains consistent with it. The price
of this direct correspondence between deployment and experiment is scalability:
one model is trained and stored per enrolled user.

The training set for user $u$ is balanced at a $1{:}1$ ratio of genuine to
impostor samples, which is the central methodological choice of the study. All
$135$ genuine windows are retained, and an equal number of impostor windows is
drawn without replacement, under a fixed random seed, from the \emph{training}
portions of the other $30$ identities, a pool of $4{,}050$ windows. No sample is
duplicated, no minority-class oversampling is applied, and no synthetic
keystrokes are generated: every training sample on both sides of the decision
boundary is a distinct window of real human typing.

Minority-class oversampling is effective in this setting: the independent
reproduction records it moving EER from $0.5768$ to $0.2552$ and preventing the
collapse onto the impostor class that the published settings otherwise produce
\cite{essig_keystroke_2025}. Replicating a small genuine set, however, lets the
optimiser see the same few typing episodes repeatedly, so the apparent
within-user distribution is narrower than the user's true typing variability,
which is precisely the quantity a keystroke biometric has to model. Keeping the
number of independent genuine observations equal to the nominal one lets us
attribute changes in error to the intervention under study, at the cost of a
smaller training set.

Evaluation deliberately abandons the training balance. In the original runs,
each user's model was evaluated one-versus-rest on $34$ genuine and $1{,}020$
impostor windows. In the validation-corrected runs, the selection and final-test
partitions each contain $17$ genuine and $510$ impostor windows per user. FAR and
FRR are computed within their respective classes and are therefore unaffected by
this ratio. All cohort figures are macro-averages over the $30$ enrolled users.
\subsection{Tuning Users, Held-Out Users, and Selection Signals}
\label{heldout}

A selection signal is any measurement used to choose a checkpoint or
configuration. It must be separated from the data used for final reporting. We
therefore use two independent separations.

First, the population is divided into a $15$-user tuning panel and $15$ users
that no hyperparameter trial visits. The latter test whether a selected
configuration transfers to different identities. Second, within each verifier,
its genuine windows and pooled impostor windows are split into validation and
final-test halves. Early stopping monitors validation EER, restores the best
checkpoint, and only then evaluates that checkpoint on the final-test partition.
Each half contains $17$ genuine and $510$ impostor windows.

The initial Stage~3 search predates this correction: its objective used the
single $34$-window evaluation partition. Its tuning-panel values are
therefore retained only as exploratory search results. We subsequently re-ran
Stage~2 and the selected balanced configuration with the $135/17/17$ protocol.
Those independent final-test results are the basis of
Section~\ref{validationresults}. The held-out-user comparison is the strongest
test because neither those identities nor their final-test windows selected the
balanced hyperparameters.

\subsection{Rationale for the Evaluated Interventions}
\label{interventionrationale}

The interventions follow the failure modes observed in the reproduction rather
than an assumption that additional optimisation must improve the model. They
also act at different points in the pipeline. A longer budget changes how long
the parameters are updated. Checkpoint selection changes which trained state is
reported, while hyperparameter search changes the optimisation conditions. The
matched-FAR test changes only the decision threshold used to inspect already
trained models. Table~\ref{tab:interventions} makes the evidence and intended
diagnostic for each step explicit.

\begin{table}[H]
\renewcommand{\arraystretch}{1.08}
\caption{Motivation and diagnostic purpose of each intervention.}
\label{tab:interventions}
\centering
\scriptsize
\setlength{\tabcolsep}{3pt}
\begin{tabular}{@{}>{\raggedright\arraybackslash}p{0.23\columnwidth}
                    >{\raggedright\arraybackslash}p{0.32\columnwidth}
                    >{\raggedright\arraybackslash}p{0.36\columnwidth}@{}}
\toprule
Intervention & Motivation & Question answered \\
\midrule
Training budget
& The inherited $15$-epoch budget may stop while the model is still improving.
& Does additional training reduce cohort EER, and where does the gain plateau? \\
Validation checkpoint
& The final epoch need not be the best state reached during fine-tuning.
& Does an independently selected checkpoint improve the final test result? \\
Hyperparameter search
& One fixed configuration may suit neither the pre-trained nor the new branch.
& Does a panel-selected configuration improve users who did not select it? \\
Matched-FAR threshold
& FAR and FRR can change solely because the decision threshold moves.
& Did score separation improve, or was a different operating point reported? \\
\bottomrule
\end{tabular}
\end{table}

\subsection{Staged Training and Checkpoint Selection}
\label{stages}

We use the released TempCharBERT implementation, initialised from
\texttt{bert-base-uncased}. Our modifications are confined to the data pipeline
above, to per-epoch metric instrumentation, and to the search harness of
Section~\ref{optuna}. Optimisation uses AdamW with linear warmup and linear
decay. Parameters are partitioned along two axes: the standard weight-decay
exemption for bias and LayerNorm terms, and a separation of the pre-trained
word-level BERT branch from the randomly initialised character and recurrent
branch, which is assigned its own, higher learning rate. Training a component
learned from scratch at the same rate as a pre-trained encoder either
under-trains the former or destabilises the latter, and this split is what the
separate learning-rate range in Table~\ref{tab:trainconfig} refers to.

The epoch budget and the checkpoint rule are handled differently across the three
stages, and those differences are the independent variable of the study.
Table~\ref{tab:trainconfig} collects the settings.

\begin{table}[H]
\renewcommand{\arraystretch}{1.03}
\caption{Experimental configuration and Stage~3 search space. The corrected
split applies to the validation-based reruns. Stage~1 used the original
$34$-window evaluation partition. Daggers mark search-boundary values.}
\label{tab:trainconfig}
\centering
\footnotesize
\setlength{\tabcolsep}{3pt}
\begin{tabular}{@{}l@{\hskip 5pt}l@{}}
\toprule
Setting & Value \\
\midrule
Initialisation & \texttt{bert-base-uncased} \\
Task & per-user binary verification \\
Population & 30 enrolled: 15 tuning / 15 held out \\
Segments per user & 169 of $L = 384$ keystrokes \\
Corrected genuine split & 135 train / 17 val. / 17 test \\
Training class ratio & 1:1, impostors undersampled \\
Duplication / synthesis & none \\
Stage 1 evaluation & one-vs-rest, 34 vs 1{,}020 \\
Corrected final test & one-vs-rest, 17 vs 510 \\
Optimiser & AdamW, linear warmup then decay \\
Parameter groups & word branch / char branch \\
Decision score & softmax $P(\mathrm{genuine})$ \\
\midrule
\textit{Stage 1} baseline & 15 then 50 epochs, no early stopping \\
\textit{Stage 2} checkpoint & $\le$50 ep., val. EER, patience 32 \\
\textit{Stage 3} search & $\le$50 ep., patience 32, Pareto front \\
                        & on FAR/FRR \\
Selected balanced rerun & $\le$50 ep., val. EER, patience 32 \\
\midrule
\multicolumn{2}{@{}l}{\textit{Stage 3 search space}, 44 trials on the 15-user panel} \\
Encoder learn.\ rate & $5\times10^{-7}$ -- $5\times10^{-6}$, log \\
Char.\ enc.\ learn.\ rate$^\dagger$ & $5\times10^{-5}$ -- $5\times10^{-4}$, log \\
Weight decay & $0.0$ -- $0.1$, linear \\
Batch size$^\dagger$ & $\{4, 8, 16\}$, categorical \\
Warmup steps & $0$ -- $50$, integer \\
Hidden / attn.\ dropout & $0.05$ -- $0.30$, linear \\
\bottomrule
\end{tabular}
\begin{flushleft}
\footnotesize $^\dagger$ All three selected presets take batch size $16$, the top
of its range, and a character-encoder learning rate within $1.6\times$ of the
range minimum.
\end{flushleft}
\end{table}

\textbf{Stage~1} trains every user for a fixed budget with no early stopping and
reports the final epoch, so all $30$ models see the same number of epochs. This
makes the per-epoch curves comparable across users and lets the budget itself be
studied. We run it first at the budget inherited from prior evaluations of this
architecture, $15$ epochs, and then at $50$, recording every metric at every
epoch.

\textbf{Stage~2} introduces per-user checkpoint selection and early stopping.
Each model is monitored on validation EER, training halts after $32$ epochs
without improvement, and the best checkpoint is restored before one final test.
Checkpoint restoration is intended to improve model quality. Early stopping
mainly avoids epochs after improvement has ceased. This distinction matters
because fine-tuned language models can vary substantially with optimisation and
data order, and validation-based early stopping is one recommended control
\cite{dodge_finetuning_2020}. A retrospective comparison with Stage~1 is used to
separate checkpoint selection from the computational saving of stopping early.

\textbf{Stage~3} searches the remaining hyperparameters
(Section~\ref{optuna}). The balanced preset is then retrained for up to $50$
epochs under the corrected protocol of Section~\ref{heldout}, and only its
final-test half is reported.

\subsection{Hyperparameter Search}
\label{optuna}

We use Optuna \cite{akiba_optuna_2019} with the multivariate Tree-structured
Parzen Estimator \cite{bergstra_tpe_2011}, over the search space of
Table~\ref{tab:trainconfig}, with per-user early stopping at patience $32$,
running $44$ trials on a panel of $15$ enrolled users. The study retains the
non-dominated front over FAR and FRR rather than a single scalar optimum, and
three configurations are selected from that front to correspond to distinct
operating trade-offs: \emph{security} (lowest FAR subject to $\mathrm{FRR} <
0.5$), \emph{balanced} (smallest $\mathrm{FAR} + \mathrm{FRR}$), and
\emph{usability} (lowest FRR subject to $\mathrm{FAR} < 0.5$). Optimising against
a panel rather than a single user follows from the per-user dispersion of
Section~\ref{validationresults}. The remaining $15$ enrolled users are not visited by any
trial.

The learning-rate ranges are deliberately small because BERT fine-tuning can be
unstable at larger rates \cite{mosbach_stability_2021}. They also include the
$10^{-6}$ rate that produced the largest step in Essig's reproduction
\cite{essig_keystroke_2025}. The newly initialised character branch receives a
separate, higher rate, while warmup and dropout control early optimisation and
regularisation \cite{howard_ulmfit_2018}.

Each trial trains $15$ models, one per panel user, so the search was limited to
$44$ completed trials. The search establishes that useful configurations were
found, not that its space was exhausted.

All experiments used PyTorch and the released TempCharBERT implementation on one
NVIDIA RTX PRO 6000 Blackwell GPU. The Stage~3 search took $167$ hours, or about
$3$~h~$50$~min per completed trial.

\subsection{Scoring, Decision and the Re-thresholding Test}
\label{rethresholdtest}

For a test segment the model emits a two-way softmax, and the probability
assigned to the genuine class is taken as the verification score $s_u$ used by
the Risk Monitor in Figure~\ref{fig:highlevelarchitecture}. Every reported accuracy metric
derives from the distribution of these scores against the ground-truth labels,
so the operating points in Section~\ref{operationalnew} are obtained by moving
the policy threshold along that distribution rather than by retraining. No score
fusion across consecutive segments is applied: each $384$-keystroke window is
scored independently. A deployed policy could aggregate successive values of
$s_u$, but the experiments deliberately measure TempCharBERT before that extra
policy layer can mask or amplify its behaviour.

An intervention can lower a reported error rate in two ways: by making the
genuine and impostor score distributions more separable, or by leaving that
separability unchanged and reporting from a different point on the same trade-off
curve. Only the first is a property of the model, and because FAR falls
monotonically as the threshold rises the second is always available. Threshold
analysis is not itself new. We use re-thresholding as a controlled
diagnostic applied uniformly to every claimed improvement. For each stage we
sweep a single global threshold over the $50$-epoch Stage~1 model until its FAR matches that
stage's FAR, then compare the FRR each achieves. A stage whose FRR cannot be
matched by re-thresholding Stage~1 has improved the score distributions. One
whose FRR can be matched has only moved along the distributions Stage~1 already
had. One convention is needed: the comparison FRR is read off a DET curve, a step
function sampled at the finitely many thresholds the test scores realise, so the
target FAR generally falls between two grid points. We interpolate linearly, and
Section~\ref{rq3} reports the resulting verdicts.

\subsection{Architecture Performance Benchmark}
\label{architecturebenchmark}

The benchmark evaluates the performance of the integrated solution using one
fixed TempCharBERT verifier for one target user. It comprises $100$ impostor
trials and does not compare model accuracy. Inference runs on a $14$-inch
MacBook Pro with an Apple M3 chip using Metal Performance Shaders (MPS).
The MacBook connects over Wi-Fi to the same local network as a dedicated
Keycloak server connected by Ethernet.

Before each measured inference, an OIDC password grant creates a fresh Keycloak
session, whose presence is confirmed through the Admin API, and a Rocket.Chat
session is established through Keycloak SAML SSO. An impostor
decision triggers an isolated integrator using the production logout helpers.
Three intervals are recorded: model verification, Keycloak logout and logout
on application. The Keycloak logout interval runs from the model decision and
accelerator synchronisation to the logout response (HTTP~204). It includes
the local integrator request, private-key loading, admin authentication and
user lookup. The logout on application interval runs from that response to
completion of the server-side WebSocket send. It includes SAML request
construction and signing, the Rocket.Chat request and response, and the
notification send.

Keycloak and Rocket.Chat session removal and receipt of the notification by a
local WebSocket client are checked outside these intervals. Login, initial
session verification, cleanup and sample gathering are also excluded. No
browser session is created. The final
interval measures signalling through server-side send completion, rather than
the time of client receipt or application-session termination.

\section{Results and Discussion}
\label{results}

The original single-split experiments explain the sequence of interventions,
while the validation-corrected runs provide the main evidence for checkpointing
and transfer to users outside the search.

\subsection{RQ1: Performance under the Controlled Protocol}
\label{rq1}

With all training windows distinct and class balance obtained by undersampling
impostors, the $15$-epoch fixed-budget run obtains an EER of $0.1707$. Extending
the same run to $50$ epochs reduces EER to $0.1474$ and raises AUC from $0.8879$
to $0.8992$. The gain becomes small after epoch $40$, so the remaining distance
from the published $0.0022$ cannot be explained by the original epoch budget
alone.

Table~\ref{tab:baselinecompact} places this result beside Essig's reproduction
ladder. The rows do not form a controlled comparison with our run: the
reproduction changes the quantity of training data and eventually evaluates a
single user, following the original protocol, whereas we use equal enrollment depth and average $30$ verifiers.
They show why the published result is protocol-sensitive, not that the
architecture alone causes the difference.

\begin{table}[H]
\renewcommand{\arraystretch}{1.05}
\caption{TempCharBERT results reported in prior work and the controlled
fixed-budget reference. The reproduction rows are cumulative. The range
covers the users evaluated under the single-user protocol.}
\label{tab:baselinecompact}
\centering
\footnotesize
\begin{tabular}{@{}lc@{}}
\toprule
Configuration & EER \\
\midrule
Original TempCharBERT \cite{10810697} & 0.0022 \\
Reproduction, stated settings \cite{essig_keystroke_2025} & 0.5768 \\
$+$ random oversampling & 0.2552 \\
$+$ notebook learning rate & 0.0507 \\
$+$ $384$-keystroke windows, single-user evaluation & 0.0034--0.0337 \\
\midrule
This work, 30 users, 15 epochs & 0.1707 \\
This work, 30 users, 50 epochs & 0.1474 \\
\bottomrule
\end{tabular}
\end{table}

\subsection{RQ2: Checkpoint Selection and Hyperparameter Search}
\label{validationresults}

Table~\ref{tab:validation} reports the new runs in which checkpoint selection
uses $17$ validation windows per identity and all metrics are then computed once
on the other $17$ final-test windows. Each final evaluation contains $17$
genuine and $510$ impostor decisions per verifier.

\begin{table}[H]
\renewcommand{\arraystretch}{1.05}
\caption{Validation-corrected final-test results. The balanced hyperparameters
were selected on the panel. The other $15$ users were not visited by the search.}
\label{tab:validation}
\centering
\scriptsize
\setlength{\tabcolsep}{3.2pt}
\begin{tabular}{@{}llccccc@{}}
\toprule
Population & Configuration & EER & FAR & FRR & AUC & ACC \\
\midrule
\multirow{2}{*}{All 30} & Checkpoint & 0.1354 & 0.1909 & \textbf{0.1157} & 0.9053 & 0.8115 \\
 & Balanced & \textbf{0.1225} & \textbf{0.1627} & 0.1471 & \textbf{0.9177} & \textbf{0.8378} \\
\midrule
\multirow{2}{*}{Panel 15} & Checkpoint & 0.1337 & 0.1783 & \textbf{0.1137} & 0.9157 & 0.8238 \\
 & Balanced & \textbf{0.1038} & \textbf{0.1756} & 0.1412 & \textbf{0.9265} & \textbf{0.8256} \\
\midrule
\multirow{2}{*}{Held-out 15} & Checkpoint & \textbf{0.1370} & 0.2035 & \textbf{0.1176} & 0.8950 & 0.7992 \\
 & Balanced & 0.1413 & \textbf{0.1498} & 0.1529 & \textbf{0.9089} & \textbf{0.8501} \\
\bottomrule
\end{tabular}
\end{table}

Validation-based checkpointing obtains a cohort EER of $0.1354$. Training stops
after $42.3$ epochs on average, a $15.5\%$ reduction from the $50$-epoch ceiling.
Consistent with Section~\ref{stages}, the gain comes from restoring the
selected checkpoint, while stopping mainly saves computation. The earlier
single-split analysis supports this distinction: selecting each Stage~1 user's
best checkpoint retrospectively gave $0.1186$, while early stopping plus
restoration gave $0.1093$. Those values are useful mechanistic evidence but are
not final estimates because the same split selected and measured the checkpoint.

The selected balanced configuration obtains $0.1225$ EER over all $30$ users,
a $9.5\%$ reduction relative to validation-based checkpointing, and improves
$17$ of the $30$ per-user EERs. The population split changes the conclusion. On
the tuning panel it improves from $0.1337$ to $0.1038$, but on the $15$ users
excluded from the search it changes from $0.1370$ to $0.1413$ and improves only
$7$ of $15$ users. The EER gain is therefore concentrated in the population that
selected the hyperparameters, but EER is not the only evidence of model quality.
The balanced preset increases AUC from $0.9157$ to $0.9265$ on the panel and
from $0.8950$ to $0.9089$ on held-out users. Because AUC evaluates score ranking
across all thresholds, the held-out increase indicates that part of the search
benefit transfers beyond the users that selected the configuration, even though
it does not reduce their EER.

The held-out comparison further separates ranking quality from a particular
operating point. The balanced preset lowers held-out FAR from $0.2035$ to
$0.1498$ while FRR changes from $0.1176$ to $0.1529$. The higher held-out AUC
therefore records a transferable improvement in the ordering of scores, while
the FAR reduction shows a potentially useful shift near the reported operating
point. Extending that improvement across the full equal-error region is the next
optimisation target.

\begin{figure}[H]
\centering
\includegraphics[width=\textwidth]{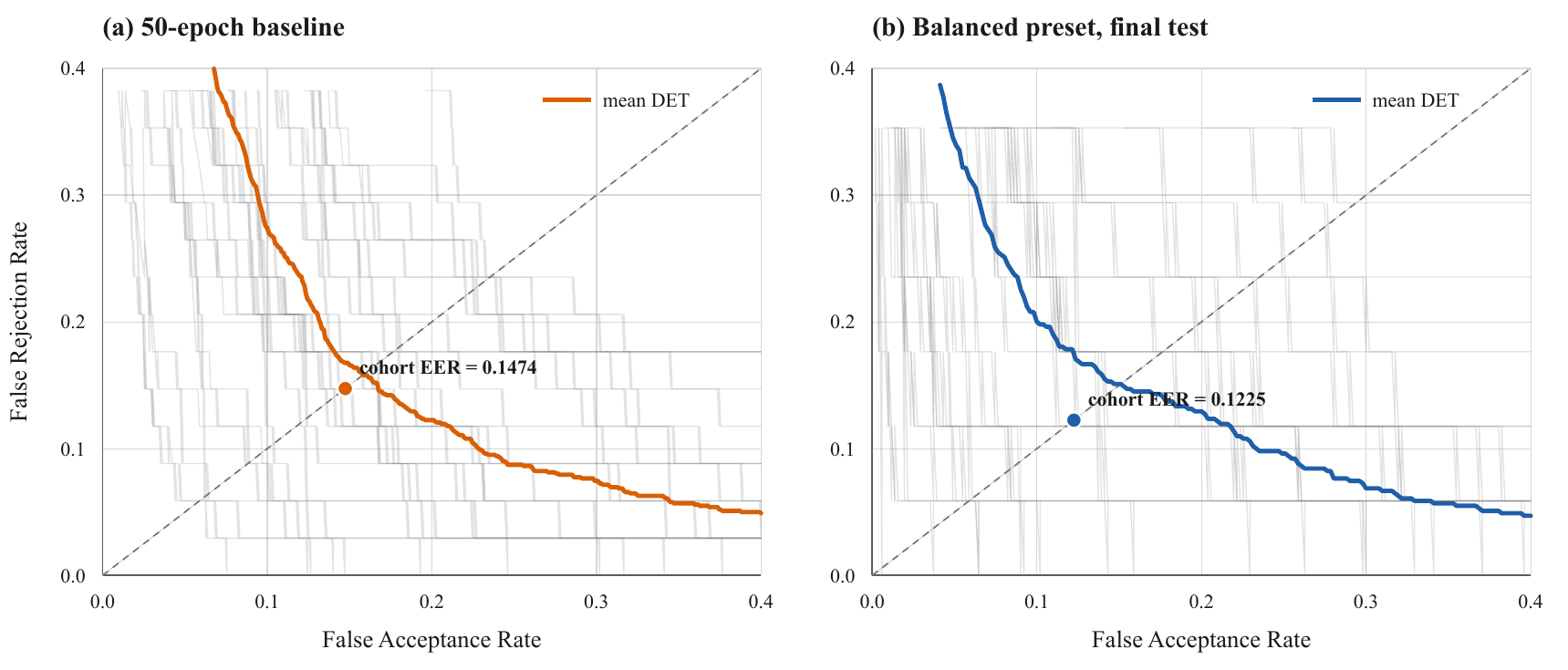}
\caption{DET curves for the $50$-epoch baseline and balanced preset.}
\label{fig:detcomparison}
\end{figure}

Figure~\ref{fig:detcomparison} complements the point estimates with the complete
FAR--FRR trade-off for all $30$ enrolled users. Thin grey lines show the
per-user curves and the coloured line shows their interpolated mean. The
baseline uses $34/1{,}020$ genuine/impostor evaluation windows per verifier,
whereas the balanced preset uses its independent final test of $17/510$ windows.
The balanced mean DET curve lies closer to the lower-left region than the
$50$-epoch reference over much of the plotted range, while the individual traces
make the remaining user variability visible. The markers report the mean of the
per-user EERs used throughout the paper: this cohort EER decreases from $0.1474$
to $0.1225$, showing the aggregate effect of checkpoint selection and balanced
hyperparameter search.

\begin{figure}[H]
\centering
\includegraphics[width=0.78\textwidth]{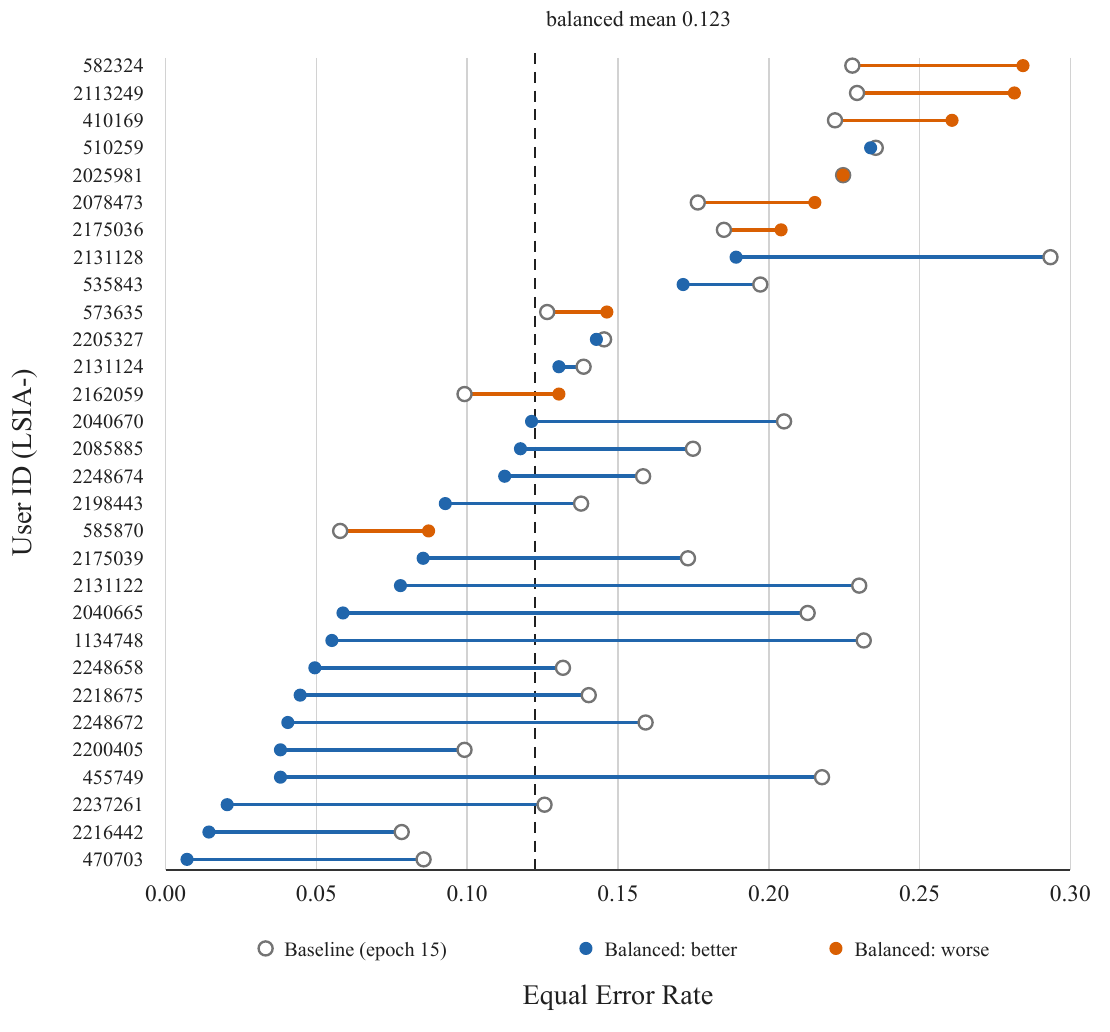}
\caption{Per-user EER for the $15$-epoch baseline and balanced preset.}
\label{fig:perusereer}
\end{figure}

Performance remains strongly user-dependent. At the $15$-epoch budget inherited
from previous evaluations, per-user EER ranges from $0.0579$ to $0.2934$ with a
standard deviation of $0.0557$. Under the balanced preset the range is $0.0071$
to $0.2843$ and the standard deviation rises to $0.0828$. Enrollment depth is
the same for every user, so sample count alone does not explain this spread.
Figure~\ref{fig:perusereer} compares these two configurations directly: hollow
grey circles mark the baseline, while filled blue and orange circles mark a
lower or higher balanced EER, respectively. The balanced value is lower for
$21$ users and higher for $9$. An exact paired Wilcoxon signed-rank test over
the per-user EERs found significantly lower error under the balanced preset
than under the $15$-epoch baseline ($T=79$, one-sided $p<0.001$). This test and
Figure~\ref{fig:perusereer} use the $15$-epoch budget of previous TempCharBERT
evaluations, so they measure the combined gain over that prior configuration,
whereas Figure~\ref{fig:detcomparison} uses the $50$-epoch reference to exclude
the effect of the longer budget. Each segment uses
the colour of its balanced endpoint, the dashed vertical line marks the balanced
cohort mean, and users are ordered by balanced EER.

\subsection{RQ3: Better Scores or a Different Threshold?}
\label{rq3}

The threshold diagnostic uses the score files available for each comparison.
The balanced preset was carried forward and evaluated on the corrected
final-test scores reported in Table~\ref{tab:validation}. The security and
usability presets were discarded because they did not improve on balanced and
were therefore not re-run under the corrected protocol. Their rows below retain
the exploratory search-stage scores, so those two comparisons are not
independent performance estimates.

Table~\ref{tab:thresholdcompact} shows that the checkpoint, security and balanced
points lie below the matched Stage~1 trade-off. The usability preset fails: its
FRR is $0.0588$, but Stage~1 reaches $0.0278$ at the same FAR. Its low rejection
rate is therefore produced by a permissive threshold on worse score
distributions.

\begin{table}[H]
\renewcommand{\arraystretch}{1.05}
\caption{Re-thresholding diagnostic using the available scores. Balanced uses
the corrected final-test scores, while the other rows use exploratory search-stage
scores. ``Matched FRR'' is the $50$-epoch Stage~1 model after moving its
threshold to the same FAR.}
\label{tab:thresholdcompact}
\centering
\footnotesize
\begin{tabular}{@{}lcccc@{}}
\toprule
Configuration & FAR & FRR & Matched FRR & Better? \\
\midrule
Checkpoint & 0.1854 & 0.0843 & 0.1196 & yes \\
Security & 0.0999 & 0.2471 & 0.3076 & yes \\
Balanced & 0.1627 & 0.1471 & 0.1559 & yes \\
Usability & 0.4310 & 0.0588 & 0.0278 & no \\
\bottomrule
\end{tabular}
\end{table}

\subsection{Architecture Performance}
\label{architectureperformance}

In all $100$ trials classified as impostor, the target user was successfully
logged out of Rocket.Chat. Keycloak session removal and WebSocket notification
receipt were also confirmed for each trial. These outcomes validate the
architecture's logout path from the impostor decision to enforcement in
Rocket.Chat under the tested conditions.
Table~\ref{tab:architecturelatency} reports the mean durations of the intervals
defined in Section~\ref{architecturebenchmark}. Model verification accounts
for the largest measured interval.

\begin{table}[H]
\centering
\caption{Architecture benchmark timings over $100$ successful impostor trials
using one fixed TempCharBERT verifier.}
\label{tab:architecturelatency}
\begin{tabular}{@{}lr@{}}
\toprule
Measured interval & Mean (ms) \\
\midrule
Model verification & 563.02 \\
Keycloak logout & 201.39 \\
Logout on application & 43.21 \\
\bottomrule
\end{tabular}
\end{table}

\subsection{Operational Meaning and Other Uses}
\label{operationalnew}

EER compares score distributions at their equal-error point, but a deployed
system must choose the threshold applied to $s_u$ in the Risk Monitor. On the
$50$-epoch Stage~1 scores, a target FAR
of $0.10$ requires rejecting $27.4\%$ of genuine windows. FAR $0.05$ requires
FRR $0.50$, and FAR $0.01$ requires FRR $0.81$. These trade-offs show that
reducing false acceptance can sharply increase rejection of legitimate
activity. Conversely, accepting the default FAR values in
Table~\ref{tab:validation} would admit too many impostor samples for a strong
security claim. In the architecture of
Figure~\ref{fig:highlevelarchitecture}, these are not abstract classifier
errors: they control how often takeover evidence is missed and how often genuine
typing contributes to a revocation request. The resulting curves make explicit
which operating regions need further improvement for security-sensitive use.

The method is not intrinsically tied to clinical writing. Its input is a stream
of characters and key timings, so the same formulation could be studied for
general document editing, remote work, online assessment or other applications
that repeatedly verify an already identified user. Each use would require new
enrolment and evaluation data from that context: vocabulary, keyboard, device,
task and typing condition can all shift the score distributions. Applications
must also decide how evidence is aggregated, how quickly a response is required,
and whether rejection locks a session, requests another factor or only raises
risk. These policy choices determine whether a given FAR/FRR trade-off is usable,
which EER alone cannot establish.

\section{Limitations and Future Work}
\label{limitations}

The study has five limitations that define its next experiments. First, the
corrected final test contains $17$ genuine windows per user, so per-user FRR
changes in increments of $1/17\simeq0.059$ and small differences are measured
coarsely. Second, the original hyperparameter search used the old single-split
protocol and one random seed. Repeating the search with validation-only
selection and multiple seeds would quantify optimisation and training
variability more directly. Third, the $15$-user search panel may not span the
full range of user-specific behaviour. A larger search population could improve
transfer across the full DET curve, although the existing $44$-trial search
already required $167$ GPU hours and a larger study may require a more efficient
strategy.

Fourth, LSIA contains Spanish clinical text. TempCharBERT can therefore learn
user-specific vocabulary or work context alongside typing rhythm, and the
present results do not establish transfer to other languages, devices or work
settings. A second dataset is needed to test domain generalisation. Fifth, the
architecture benchmark covers one verifier and $100$ impostor trials on one
local-network deployment, so it does not establish latency under concurrent
load or across network conditions. Only mean timings
are reported, leaving latency variability unquantified. Live experiments should
also include typing-window collection, repeated-score policies and browser
enforcement to measure the full takeover-detection and access-revocation delay.

Future research could investigate how confidence in a user's identity should
be revised over extended sessions as behaviour, devices and working conditions
change, including when behavioural evidence suffices to maintain access and when
additional verification is warranted. Evaluation across languages and keyboard
layouts, and fusion of keystroke dynamics with other behavioural and contextual
signals, could establish which typing characteristics remain stable and whether
other signals add complementary evidence while limiting personal-data
collection.

A further exploratory direction is authentication in sessions where control
passes between a person and an AI agent. Keystroke and keyboard-interaction
patterns may help distinguish human input from automated activity, although
recognising automated input does not establish which agent produced it, and
automated interactions may lack the timing structure on which human keystroke
biometrics rely.

\section{Conclusion}
\label{conclusion}

This study establishes a reproducible sequence of improvements to TempCharBERT
under a controlled, population-based protocol. For RQ1, with no duplicated or
synthetic training samples, the $50$-epoch reference obtains $0.1474$ EER over
$30$ users. For RQ2, validation-based checkpoint selection reduces EER to
$0.1354$, and the selected balanced configuration reduces it further to
$0.1225$, a $16.9\%$ relative reduction from the fixed-budget reference and a
$9.5\%$ reduction from checkpointing alone. For RQ3, the matched-FAR test
confirms that the checkpoint and balanced results reflect stronger score
separation rather than a more permissive threshold.

The gains extend beyond the cohort EER: the balanced configuration increases
AUC on both the search panel and held-out users, so its improvement in score
ranking transfers beyond the users used for selection. The main outcome is
therefore both a better TempCharBERT configuration and a stronger way to
demonstrate that improvement, since reporting AUC, DET curves and matched-FAR
comparisons alongside EER makes the gains interpretable across users and
operating points.

These gains do not by themselves make the verifier a production logout trigger.
On the $50$-epoch Stage~1 scores, reducing FAR to $0.10$ requires rejecting $27.4\%$
of genuine windows, and FAR $0.01$ requires rejecting $81\%$. The threshold
applied to $s_u$ is therefore a policy decision: it sets how often takeover
evidence is missed against how often genuine typing contributes to a revocation
request, and it must be chosen for each deployment rather than inherited from
the equal-error point.

The architectural contribution places that verifier inside a practical
continuous-authentication loop: the authenticated identity selects the per-user
model, successive typing windows produce risk decisions, and a detected threat
is translated into coordinated revocation at Keycloak, the SAML applications
and the browser. Unlike prior identity-platform integrations, which evaluate
risk only during authentication \cite{bartos-adaptive-authn-keycloak}, it
extends that model to in-session revocation without embedding the verifier in
each protected application. In the benchmark, all $100$ trials classified as
impostor resulted in logout from Rocket.Chat, with Keycloak session removal and
notification delivery confirmed, and the two logout intervals together took
about $245$~ms on average after the model decision.

\section*{Declaration of generative AI and AI-assisted technologies in the
manuscript preparation process}

During the preparation of this work, the author used OpenAI Codex and Claude Code to assist with
language editing, manuscript organisation and the preparation of plotting code.
After using this service, the author reviewed and edited the content as needed,
verified the reported results against the underlying data and takes full
responsibility for the content of the published article.

\bibliographystyle{elsarticle-num}
% Use the shared bibliography at the project root.
\bibliography{Ciber}
\end{document}